\documentclass[aps,pra,reprint,amsmath,amssymb,superscriptaddress]{revtex4-2}
\usepackage{graphicx,bm}
\usepackage[hidelinks]{hyperref}
\begin{document}
\title{Wide-field Quantum Imaging with Undetected Photons Using Bright Squeezed Vacuum}
\author{Mahtab Amooei}
\email{mamoo074@uottawa.ca}
\affiliation{Department of Physics, University of Ottawa, Ottawa, Ontario K1N 6N5, Canada}
\author{Robert W. Boyd}
\affiliation{Department of Physics, University of Ottawa, Ottawa, Ontario K1N 6N5, Canada}
\affiliation{The Institute of Optics, University of Rochester, Rochester, New York 14627, USA}
\author{Jeremy Upham}
\affiliation{Department of Physics, University of Ottawa, Ottawa, Ontario K1N 6N5, Canada}
\author{R. Margoth Córdova-Castro}
\affiliation{Department of Physics, University of Ottawa, Ottawa, Ontario K1N 6N5, Canada}

\begin{abstract}
Quantum imaging with undetected photons (QIUP) has attracted considerable attention, in part because of its seemingly counterintuitive properties. Early work on QIUP was limited to the use of weak pumping, where the light generated by the nonlinear interaction consists of individual photon pairs. At stronger pumping the generated light constitutes bright squeezed vacuum, which has very different statistical properties. We present laboratory results for QIUP for a standard test chart and for a biological sample (a mosquito larva).  We find that stronger pumping makes details of the object more discernible, in agreement with theory. We also find that, for weak pumping, loss in the object path leads to degraded imaging quality, but that QUIP with strong pumping is largely immune to such loss. These results offer a practical route for high-contrast imaging of weakly transmitting objects.
\end{abstract}
\maketitle

Quantum imaging with undetected photons (QIUP) uses one beam of light to illuminate an object and another to form its image, without detecting the light that interacts with the object~\cite{Lemos2014,Lahiri2015,Shapiro2015}. In a standard QIUP setup, two coherently pumped nonlinear crystals each generate entangled signal and idler beams at different wavelengths through parametric down-conversion (PDC). The idler from the first crystal passes through the object to be imaged and then through the second crystal, where it overlaps the idler generated in this crystal. This overlap induces mutual coherence between the two signal beams, allowing them to interfere on a camera ~\cite{Zou1991,Wang1991}. The object’s transmission and phase are encoded in the signal interference pattern, even though neither signal beam has interacted with the object. By separating the probe (idler) and detection (signal) wavelengths, QIUP allows objects to be probed at wavelengths where detectors are inefficient and imaged where standard detectors are more sensitive. This approach has enabled infrared spectroscopy, microscopy, and hyperspectral imaging using undetected photons~\cite{Kalashnikov2016,Kviatkovsky2020,Paterova2020,Placke2026,Lemos2022,Defienne2024}.

Most QIUP experiments operate in the low-gain regime of PDC, where the probability of generating more than one photon pair per mode is small. In this regime, the idler amplitude transmission $\tau$ sets the upper limit on fringe visibility. This limitation arises because loss in the idler path makes emission from the two crystals partially distinguishable. This partial distinguishability reduces the degree of mutual coherence between the two signal beams to $\tau$~\cite{Lahiri2015,Zou1991,Gemmell2023}. The fringe visibility reaches this limit when the two signal intensities are equal~\cite{Gemmell2023,Roeder2026}. Consequently, an absorbing sample reduces the fringe visibility used to form its image. Lossy probe paths are common in applications that motivate the technique, including mid-infrared imaging of water-rich tissue~\cite{Kviatkovsky2020,Placke2026}, coherence tomography of weak reflections~\cite{Vanselow2020}, terahertz sensing~\cite{Kutas2020}, and stand-off sensing with backscattered light~\cite{Dong2025}. In these settings, attenuation is not merely an experimental imperfection: it is often the central constraint that determines whether object features remain detectable.  A method that preserves measurable interference visibility despite probe-path loss would therefore address a key obstacle to extending QIUP beyond low-loss laboratory demonstrations.


\begin{figure*}[t]
\centering
\includegraphics[width=0.95\textwidth]{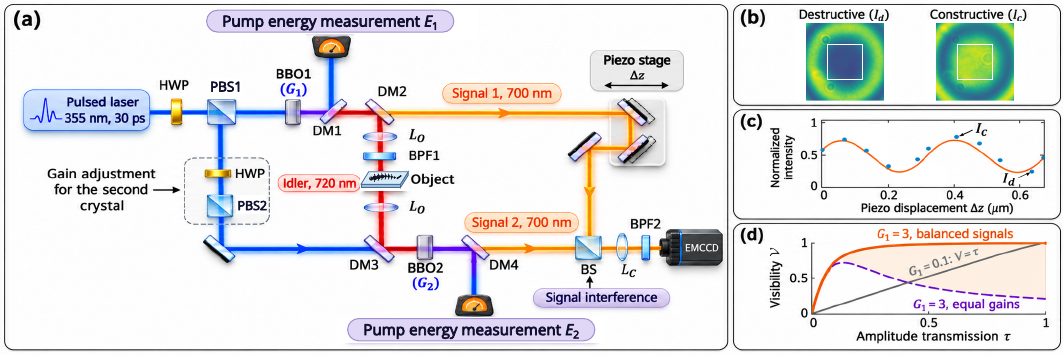}
\caption{ (a) Schematic of the QIUP experimental setup. The spatial structure of the 
object is encoded in the interference pattern of the two signal beams and is 
recorded by an EMCCD camera. The HWP and PBS2 allow switching from equal pumping to balanced signal intensities by reducing the pump energy of the second crystal. $E_1$ and $E_2$ denote the measured pump pulse energies. (b) Representative destructive ($I_d$) and constructive ($I_c$) 
interference images, with the region of interest (ROI) outlined in white. (c) Averaged signal intensity within the ROI versus piezo displacement $\Delta z$, with a sinusoidal fit. (d) Theoretical fringe visibility versus idler amplitude transmission 
$\tau$ for balanced signals and equal pumping at $G_1=3$, compared 
with the low-gain limit $\mathcal{V}=\tau$.
HWP, half-wave plate; PBS1 and PBS2, polarizing beam splitter; BBO1 and BBO2, $\beta$-barium borate crystals; DM1--DM4, dichroic mirrors; $L_o$ and $L_c$, lenses; BPF1 and BPF2, 10-nm bandpass filters centered at 720 and 700~nm, respectively; BS, beam splitter; EMCCD, electron-multiplying charge-coupled device camera.}
\label{fig:setup}
\end{figure*}

At high parametric gain, unseeded PDC generates bright squeezed vacuum (BSV), a bipartite entangled state with many photons per mode \cite{Agafonov2010}. In this regime, the idler transmitted from the first crystal stimulates emission in the second. As a result, the degree of mutual coherence between the two signal beams can exceed the idler amplitude transmission $\tau$ \cite{Hashimoto2024, Machado2020}. As the gain increases, the degree of mutual coherence is predicted to approach unity for any nonzero idler transmission $\tau$ ~\cite{Belinsky1992,Wiseman2000,Kolobov2017,Machado2024, Houde2026}. However, fringe visibility depends not only on the mutual coherence between the signal beams but also on their relative intensities. When the two crystals are pumped equally, stimulated emission makes the second signal brighter than the first, and the resulting intensity imbalance can reduce visibility even as mutual coherence increases.

A theoretical study proposed compensating for this intensity imbalance by reducing the gain of the second crystal~\cite{Kolobov2017}. When the signal intensities are balanced, the fringe visibility can exceed the low-gain limit $\tau$. To our knowledge, this approach has not yet been experimentally demonstrated for wide-field QIUP at high parametric gain. The key experimental question is whether the predicted coherence enhancement can lead to a measurable imaging advantage in the presence of realistic imperfections, including mode mismatch, loss, and detector noise. In this paper, we address this question by using a two-crystal QIUP interferometer operating in the BSV regime, with independent control of the two pump intensities. We compare two configurations over a range of idler amplitude transmissions and parametric gains of the two BBO crystals, $G_1$ and $G_2$, respectively. In the equal-pumping configuration ($G_1=G_2$), both crystals receive the same pump pulse energy. In the balanced-signal configuration, we keep $G_1$ fixed and adjust $G_2$ until the two signal intensities at the camera are equal. Our results show that signal intensity balancing reveals a high-gain visibility advantage that is hidden under equal pumping. At the highest gain studied ($G_1=3.07$), the measured visibility exceeds the low-gain limit at every measured transmission.

The fringe visibility, $\mathcal{V}$, depends on both the mutual coherence of the signal beams and their intensity balance. Let $I_1$ and $I_2$ be the individual signal intensities at the camera, $\eta=I_2/I_1$ their ratio, and $\mu$ the normalized mutual coherence between the beams. Two-beam interference gives
\begin{equation}
\mathcal{V}=\frac{I_{\max}-I_{\min}}{I_{\max}+I_{\min}}=|\mu|\,\frac{2\sqrt{\eta}}{1+\eta}.
\label{eq:vis}
\end{equation}
When the intensities are equal ($\eta=1$), the visibility is equal to $|\mu|$. An intensity imbalance lowers the visibility even if the beams are fully coherent. To determine how gain and idler loss affect $|\mu|$ and $\eta$, we follow the model of Kolobov \textit{et al.} ~\cite{Kolobov2017}. The model assumes perfect mode matching between the transmitted idler from the first crystal and the idler mode of the second. Let $T=\tau^2$ be the idler intensity transmission and $n_j=\sinh^2 G_j$ the mean photon number generated per mode by crystal $j$ at parametric gain $G_j$ in the absence of a seed ~\cite{Wiseman2000, Kolobov2017}. The model gives
\begin{equation}
\begin{aligned}
I_1 &= C n_1,\\
I_2 &= C n_2(1+Tn_1),\\
|\mu|^2 &= \frac{T(1+n_1)}{1+Tn_1}.
\end{aligned}
\label{eq:moments}
\end{equation}
Here, $C$ is the common conversion factor relating the mean photon number per signal mode to the intensity at the camera, accounting for the 50:50 beam splitter and detection efficiency. The term proportional to $Tn_1$ in $I_2$ accounts for emission stimulated by the transmitted idler.
\begin{figure*}[t]
\centering
\includegraphics[width=0.90\linewidth]{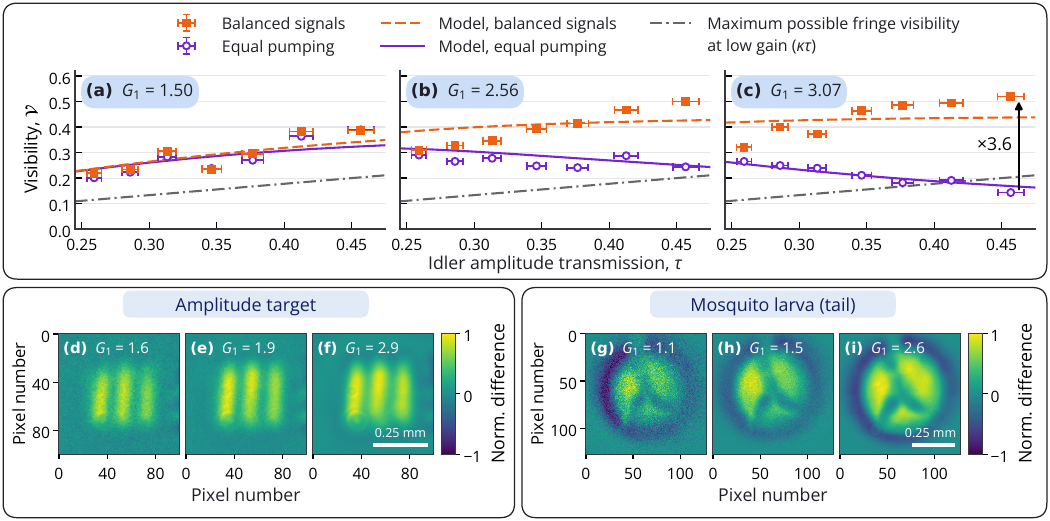}
\caption{Visibility enhancement and wide-field imaging at high 
parametric gain. (a)--(c) Fringe visibility $\mathcal{V}$ versus 
idler amplitude transmission $\tau$ for equal pumping (open circles) 
and balanced signals (filled squares) at three gains of crystal 1. 
Error bars indicate the standard error of the mean from repeated measurements and are mostly smaller than the markers. The solid and 
dashed curves show the predictions of Eq.~(3), jointly fitted to all 
42 data points using a single contrast factor $\kappa=0.44$. 
The dot-dashed curves indicate the low-gain visibility limit 
($\kappa\tau$) for our setup. The arrow in (c) indicates the 
3.6-fold visibility enhancement achieved by balancing the signals 
at $\tau=0.46$. (d)--(i) Wide-field images acquired in the balanced-signal configuration. Each image is obtained by separately averaging the frames recorded near constructive and destructive interference and subtracting the latter from the former to isolate the interference signal. The resulting difference images are individually normalized. Panels (d)--(f) show an amplitude test target, and panels (g)--(i) show the tail of a mosquito larva.}
\label{fig:vis}
\end{figure*}

With equal crystal gains ($G_2=G_1$), this stimulated contribution makes the second signal brighter than the first; therefore, increasing the gain eventually lowers the visibility. In the balanced-signal configuration, we compensate for the extra emission by lowering the gain of the second crystal until the signal intensities are equal ($\eta=1$). We substitute Eq.~\eqref{eq:moments} into Eq.~\eqref{eq:vis} to obtain the fringe visibilities for equal pumping ($\mathcal{V}_{\mathrm{eq}}$) and balanced signals ($\mathcal{V}_{\mathrm{bal}}$) as
\begin{equation}
\begin{aligned}
\mathcal{V}_{\mathrm{eq}} &= \frac{2\sqrt{T(1+n_1)}}{2+Tn_1},\\
\mathcal{V}_{\mathrm{bal}} &= |\mu|=\sqrt{\frac{T(1+n_1)}{1+Tn_1}}.
\end{aligned}
\label{eq:model}
\end{equation}
In the low-gain limit ($n_1\rightarrow 0$), both visibilities in Eq.~\eqref{eq:model} approach $\tau$.
At higher gains, balancing the signal intensities allows the fringe visibility to reach the enhanced degree of mutual coherence and thereby exceed the low-gain limit $\tau$, as given by the second expression in Eq.~\eqref{eq:model} and illustrated in Fig.~\ref{fig:setup}(d).

Figure~\ref{fig:setup}(a) shows our experimental setup. Two identical 3-mm-long $\beta$-barium borate (BBO) crystals, cut for type-I phase matching, are pumped at 355~nm by the third harmonic of a Nd:YAG laser (EKSPLA PL2231). This system delivers 30-ps pulses at a repetition rate of 50~Hz. The pump is spatially filtered to obtain a near-Gaussian beam profile and is then divided between the two crystals using a half-wave plate and a polarizing beam splitter. A second half-wave plate and polarizing beam splitter in the pump arm of crystal~2 allow us to adjust its pump energy while keeping that of crystal~1 fixed. An energy meter after each crystal records the pump energy $E$ for each pulse.

Crystal~1 generates signal photons at $\lambda_s=700$~nm and idler photons at $\lambda_i=720$~nm. A dichroic mirror separates the two beams. The idler passes through a 10-nm bandpass filter and a $4f$ relay system that images crystal~1 onto crystal~2. The relay consists of two lenses ($L_o$) of focal length $f_o=100$~mm separated by 200 mm, with the object placed in their common Fourier plane. We vary the idler loss by inserting neutral-density filters into the idler path. To measure the intensity transmission $T$ of each neutral-density filter, we use light from a white-light lamp passed through a 10-nm bandpass filter centered at 720~nm. The corresponding amplitude transmissions $\tau=\sqrt{T}$ range from 0.26 to 0.46.


The two signal beams are recombined at a 50:50 beam splitter. To observe interference, we match the optical path length of signal~1 to the sum of the optical path lengths of signal~2 and of the idler between the two crystals, to within the signal coherence length. At one output of the beam splitter, a camera lens $L_c$ of focal length $f_c = 300$~mm images the crystals' far field onto an Andor iXon 897 electron-multiplying charge-coupled device camera (EMCCD) at a resolution of 128 $\times$ 128 pixels with individual pixel size 16~$\mu$m $\times$ 16~$\mu$m. A 10-nm bandpass filter centered at 700~nm precedes the camera. The object is imaged with a magnification of $(f_c/f_o)(\lambda_s/\lambda_i)=2.9$~\cite{Lemos2014}. The laser triggers the camera so that each 0.1-ms exposure records the signal generated by a single pump pulse. For each experimental setting, we scan the phase $\phi$ of signal 1 over two to three fringe periods using two piezo-driven mirrors, recording 1000 frames at each piezo displacement. Figures ~\ref{fig:setup}(b) and ~\ref{fig:setup}(c) show representative interference patterns and the corresponding intensity averaged over a region of interest (ROI). We extract $I_{\max}$ and $I_{\min}$ and calculate the visibility using Eq.~\eqref{eq:vis}.

With the idler path blocked, we calibrate the gain of each crystal independently by measuring its signal intensity $J$ as a function of pump pulse energy $E$. For each crystal, we fit the data to $J=A\sinh^2(\gamma\sqrt{E})$, where $A$ and $\gamma$ are fitting parameters. We then define the experimental gain as $G_{\mathrm{e}}=\gamma\sqrt{E}$ and use this value for the parametric gain $G$ in the theoretical model. The independently measured gains of the two crystals agreed closely at equal pump energies, so we use $G_2=G_1$ in modeling the equal-pumping configuration. The gains reported below refer to the crystal~1. We measured the visibility at $G_1=1.50$, $2.56$, and $3.07$.

In the equal-pumping configuration, both crystals receive the same pump pulse energy. In the balanced-signal configuration, for each idler amplitude transmission $\tau$ we keep the pump energy of crystal 1 fixed and lower that of crystal 2 until the two signal intensities at the camera are equal. We measure each signal intensity separately by blocking the other signal beam.

Figure~\ref{fig:vis} shows how fringe visibility varies with the idler amplitude transmission $\tau$ for the equal-pumping and balanced-signal configurations. At the lowest gain studied, $G_1=1.5$ [Fig.~\ref{fig:vis}(a)], the two configurations give similar visibilities. Here, $Tn_1$ in Eq.~\eqref{eq:moments} remains below 1 across the measured idler transmission range, so the intensity imbalance from stimulated emission has little effect on the visibility. 
At higher gains [Figs.~\ref{fig:vis}(b) and \ref{fig:vis}(c)], the two configurations show different trends. Under equal pumping, increasing $\tau$ strengthens stimulated emission in crystal~2 and further increases the signal intensity imbalance. As a result, visibility $\mathcal{V}_{eq}$ shows no clear increase with $\tau$ at $G_1=2.56$ and decreases with $\tau$ at $G_1=3.07$. With balanced signal intensities, visibility $\mathcal{V}_{bal}$ increases with $\tau$ at both gains and, at $G_1=3.07$, exceeds the low-gain limit $\tau$ at every measured transmission. At this highest gain and $\tau=0.46$, balancing the signals raises the visibility by a factor of 3.6.

To compare our experimental results with Eq.~\eqref{eq:model}, we fit the measured fringe visibilities for both configurations and all three gains with a single multiplicative factor $\kappa$. The fitted value, $\kappa=0.44$, accounts for the reduction in the visibility due to imperfect spatial and temporal overlap of the two signal beams and residual misalignment. To account for these experimental imperfections, we also multiply the theoretical low-gain visibility limit $\tau$ by $\kappa$. The resulting value, $\kappa\tau$, represents the maximum fringe visibility expected at low gain for our experimental setup and is shown by the dot-dashed curve in Fig.~\ref{fig:vis}.

The model captures the growing separation between the visibilities for equal-pumping and balanced-signal configurations at higher gains, but provides a less accurate description of the measured visibilities for balanced signals. One possible explanation is that the overlap of the two signal beams varies as we rebalance their intensities. At each idler transmission, we adjust the pump energy of crystal~2 to equalize the detected signal intensities. Because the spatial and temporal mode structure of high-gain PDC depends on pump energy~\cite{Sharapova2020,Amooei2025,Kulkarni2022, Thekkadath2024}, this adjustment can change how well the signal from crystal~2 interferes with that from crystal~1.

Figures~\ref{fig:vis}(d)--\ref{fig:vis}(i) show wide-field images acquired in the balanced-signal configuration. To isolate the interference signal, we separately average the frames recorded near constructive and destructive interference and subtract the latter from the former. Each image is individually normalized to highlight the spatial features of the samples, without comparing absolute signal intensities at different gains. Figures ~\ref{fig:vis}(d)--\ref{fig:vis}(f)  show an amplitude object in the form of a portion of a standard resolution test target, while Figs.~\ref{fig:vis}(g)--\ref{fig:vis}(i) show the tail of a mosquito larva. For both objects, the images appear more speckled at lower gains, whereas the bars of the test target and the spatial features of the larval tail become increasingly discernible at higher gains.

It should be noted that if the idler path is completely opaque, $\tau=0$, the mutual coherence vanishes at any gain, so balancing cannot restore interference. A given pump setting can balance only one value of $T$, so a nonuniform object can be balanced only on average. Even when the signals are balanced, higher fringe visibility does not necessarily mean a higher signal-to-noise ratio (SNR)~\cite{Kolobov2017} or greater sensitivity to small changes in transmission. As the balanced visibility approaches saturation at high gain, it becomes less sensitive to changes in transmission [Fig.~\ref{fig:setup}(d)]. The precision with which $T$ can be inferred also depends on the measurement noise.

In conclusion, we have shown that when performing QIUP, the fringe visibility in the presence of idler attenuation can surpass the low-gain limit by operating in the high-gain (BSV) regime. The idler transmitted from the first crystal stimulates emission in the second, increasing the mutual coherence of the two signal beams. Under equal pumping, stimulated emission also makes the second signal brighter than the first, reducing fringe visibility. Lowering the pump energy of the second crystal balances the signal intensities, allowing the enhanced mutual coherence to be observed directly through the fringe visibility. At the highest gain studied ($G_1=3.07$), balancing the signals yielded approximately 3.6 times the visibility obtained with equal pumping at $\tau=0.46$ [Fig.~\ref{fig:vis}(c)]. At the same transmission, increasing $G_1$ from 1.50 to 3.07 with the signals balanced raised the visibility from 0.39 to 0.52, exceeding the low-gain limit [Figs.~\ref{fig:vis}(a) and ~\ref{fig:vis}(c)].

We also used the quantum interferometer with balanced signal beams to record wide-field images of an amplitude test chart and the tail of a mosquito larva. Increasing the gain improved the interference contrast of the test target bars and made spatial features in the larval tail more discernible, demonstrating that the coherence enhancement can lead to an imaging advantage under realistic experimental conditions. The ability to improve contrast in wide-field images even when the probe is strongly attenuated is particularly relevant to mid-infrared microscopy of absorbing samples and to stand-off sensing, where only a small fraction of the probe light returns.

\begin{acknowledgments}
{\sloppy This work was supported by the Natural Sciences and Engineering Research Council of Canada through Alliance Consortia Quantum grants ALLRP/578468-2022 and Alliance Grants - Mitacs Accelerate ALLRP/592522-2023, as well as the Canada Research Chairs program under award 950-231657. Also, RWB acknowledges support by the US National Science Foundation award 2138174\par}
\end{acknowledgments}
\par\noindent\textbf{Disclosures.} The authors declare no conflicts of interest.
\nopagebreak[4]
\par\noindent\textbf{Data availability.} Data are available upon request.

\makeatletter
\let\auto@bib@innerbib\@empty
\let\write@bibliographystyle\relax
\makeatother


\begin{thebibliography}{99}
\bibitem{Lemos2014} G. B. Lemos, V. Borish, G. D. Cole, S. Ramelow, R. Lapkiewicz, and A. Zeilinger, ``Quantum imaging with undetected photons,'' Nature \textbf{512}, 409 (2014).

\bibitem{Lahiri2015} M. Lahiri, R. Lapkiewicz, G. B. Lemos, and A. Zeilinger, ``Theory of quantum imaging with undetected photons,'' Phys. Rev. A \textbf{92}, 013832 (2015).

\bibitem{Shapiro2015} J. H. Shapiro, D. Venkatraman, and F. N. C. Wong, ``Classical imaging with undetected photons,'' Sci. Rep. \textbf{5}, 10329 (2015).

\bibitem{Zou1991} X. Y. Zou, L. J. Wang, and L. Mandel, ``Induced coherence and indistinguishability in optical interference,'' Phys. Rev. Lett. \textbf{67}, 318 (1991).

\bibitem{Wang1991} L. J. Wang, X. Y. Zou, and L. Mandel, ``Induced coherence without induced emission,'' Phys. Rev. A \textbf{44}, 4614 (1991).

\bibitem{Kalashnikov2016} D. A. Kalashnikov, A. V. Paterova, S. P. Kulik, and L. A. Krivitsky, ``Infrared spectroscopy with visible light,'' Nat. Photonics \textbf{10}, 98 (2016).

\bibitem{Kviatkovsky2020} I. Kviatkovsky, H. M. Chrzanowski, E. G. Avery, H. Bartolomaeus, and S. Ramelow, ``Microscopy with undetected photons in the mid-infrared,'' Sci. Adv. \textbf{6}, eabd0264 (2020).

\bibitem{Paterova2020} A. V. Paterova, S. M. Maniam, H. Yang, G. Grenci, and L. A. Krivitsky, ``Hyperspectral infrared microscopy with visible light,'' Sci. Adv. \textbf{6}, eabd0460 (2020).

\bibitem{Placke2026} M. Placke, C. Lindner, F. Mann, I. Kviatkovsky, H. M. Chrzanowski, H. Bartolomaeus, F. K\"uhnemann, and S. Ramelow, ``Mid-IR hyperspectral imaging with undetected photons,'' Optica \textbf{13}, 328 (2026).

\bibitem{Lemos2022} G. B. Lemos, M. Lahiri, S. Ramelow, R. Lapkiewicz, and W. N. Plick, ``Quantum imaging and metrology with undetected photons: tutorial,'' J. Opt. Soc. Am. B \textbf{39}, 2200 (2022).

\bibitem{Defienne2024} H. Defienne, W. P. Bowen, M. Chekhova, G. B. Lemos, D. Oron, S. Ramelow, N. Treps, and D. Faccio, ``Advances in quantum imaging,'' Nat. Photonics \textbf{18}, 1024 (2024).

\bibitem{Gemmell2023} N. R. Gemmell, J. Fl\'orez, E. Pearce, O. Czerwinski, C. C. Phillips, R. F. Oulton, and A. S. Clark, ``Loss-compensated and enhanced midinfrared interaction-free sensing with undetected photons,'' Phys. Rev. Appl. \textbf{19}, 054019 (2023).

\bibitem{Roeder2026} F. Roeder, R. Pollmann, V. Quiring, C. Eigner, B. Brecht, and C. Silberhorn, ``Toward integrated sensors for optimized optical coherence tomography with undetected photons,'' Phys. Rev. Appl. \textbf{25}, 034031 (2026).

\bibitem{Vanselow2020} A. Vanselow, P. Kaufmann, I. Zorin, B. Heise, H. M. Chrzanowski, and S. Ramelow, ``Frequency-domain optical coherence tomography with undetected mid-infrared photons,'' Optica \textbf{7}, 1729 (2020).

\bibitem{Kutas2020} M. Kutas, B. Haase, P. Bickert, F. Riexinger, D. Molter, and G. von Freymann, ``Terahertz quantum sensing,'' Sci. Adv. \textbf{6}, eaaz8065 (2020).

\bibitem{Dong2025} J. Dong, W. Nie, A. C. Cardoso, H. Zhou, J. Zhang, J. G. Rarity, and A. S. Clark, ``Open-path methane sensing via backscattered light in a nonlinear interferometer,'' APL Photonics \textbf{10}, 116106 (2025).

\bibitem{Agafonov2010} I. N. Agafonov, M. V. Chekhova, and G. Leuchs, ``Two-color bright squeezed vacuum,'' Phys. Rev. A \textbf{82}, 011801(R) (2010).

\bibitem{Hashimoto2024} K. Hashimoto, D. B. Horoshko, M. I. Kolobov, Y. Michael, Z. Gefen, and M. V. Chekhova, ``Fourier-transform infrared spectroscopy with undetected photons from high-gain spontaneous parametric down-conversion,'' Commun. Phys. \textbf{7}, 217 (2024).

\bibitem{Machado2020} G. J. Machado, G. Frascella, J. P. Torres, and M. V. Chekhova, ``Optical coherence tomography with a nonlinear interferometer in the high parametric gain regime,'' Appl. Phys. Lett. \textbf{117}, 094002 (2020).

\bibitem{Belinsky1992} A. V. Belinsky and D. N. Klyshko, ``Interference of classical and non-classical light,'' Phys. Lett. A \textbf{166}, 303 (1992).

\bibitem{Wiseman2000} H. M. Wiseman and K. M{\o}lmer, ``Induced coherence with and without induced emission,'' Phys. Lett. A \textbf{270}, 245 (2000).

\bibitem{Kolobov2017} M. I. Kolobov, E. Giese, S. Lemieux, R. Fickler, and R. W. Boyd, ``Controlling induced coherence for quantum imaging,'' J. Opt. \textbf{19}, 054003 (2017).

\bibitem{Machado2024} G. J. Machado, L. Sendra, A. Vall\'es, and J. P. Torres, ``Complementarity relationship between coherence and path distinguishability in an interferometer based on induced coherence,'' Phys. Rev. A \textbf{110}, 012421 (2024).

\bibitem{Houde2026} M. Houde, F. Roeder, C. Silberhorn, B. Brecht, and N. Quesada, ``High-gain effects in broadband continuous-wave parametric down conversion sources and measurements with undetected photons,'' New J. Phys. \textbf{28}, 074509 (2026).

\bibitem{Sharapova2020} P. R. Sharapova, G. Frascella, M. Riabinin, A. M. P\'erez, O. V. Tikhonova, S. Lemieux, R. W. Boyd, G. Leuchs, and M. V. Chekhova, ``Properties of bright squeezed vacuum at increasing brightness,'' Phys. Rev. Res. \textbf{2}, 013371 (2020).

\bibitem{Amooei2025} M. Amooei, G. Kulkarni, J. Upham, and R. W. Boyd, ``Efficient characterization of spatial Schmidt modes of multiphoton entangled states produced from high-gain parametric down-conversion,'' Phys. Rev. A \textbf{111}, 023714 (2025).

\bibitem{Kulkarni2022} G. Kulkarni, J. Rioux, B. Braverman, M. V. Chekhova, and R. W. Boyd, ``Classical model of spontaneous parametric down-conversion,'' Phys. Rev. Res. \textbf{4}, 033098 (2022).

\bibitem{Thekkadath2024} G. Thekkadath, M. Houde, D. England, P. Bustard, F. Bouchard, N. Quesada, and B. Sussman, ``Gain-induced group delay in spontaneous parametric down-conversion,'' Phys. Rev. Lett. \textbf{133}, 203601 (2024).
\end{thebibliography}
\end{document}